\documentclass[10pt,twocolumn,letterpaper]{article}

\PassOptionsToPackage{table}{xcolor}
\usepackage[cameraready]{cvpr}     

\usepackage{amsmath,amsfonts,bm}

\newcommand{\figleft}{{\em (Left)}}

\newcommand{\figright}{{\em (Right)}}
\newcommand{\figtop}{{\em (Top)}}
\newcommand{\figbottom}{{\em (Bottom)}}
\newcommand{\captiona}{{\em (a)}}
\newcommand{\captionb}{{\em (b)}}
\newcommand{\captionc}{{\em (c)}}

\def\eqref#1{equation~\ref{#1}}

\def\1{\bm{1}}

\def\vf{{\bm{f}}}

\def\vx{{\bm{x}}}
\def\vy{{\bm{y}}}

\def\evlambda{{\lambda}}

\def\mC{{\bm{C}}}

\def\mF{{\bm{F}}}

\def\mX{{\bm{X}}}
\def\mY{{\bm{Y}}}

\DeclareMathAlphabet{\mathsfit}{\encodingdefault}{\sfdefault}{m}{sl}
\SetMathAlphabet{\mathsfit}{bold}{\encodingdefault}{\sfdefault}{bx}{n}

\newcommand{\Ls}{\mathcal{L}}

\usepackage{microtype}

\usepackage{tabularx,multirow,cancel}
\usepackage{cuted}
\usepackage{float} 

\definecolor{lightgray}{gray}{0.9}
\definecolor{purple}{RGB}{201,185,226}
\definecolor{lightpurple}{RGB}{245,235,252}

\definecolor{cvprblue}{rgb}{0.21,0.49,0.74}
\usepackage[pagebackref,breaklinks,colorlinks,allcolors=cvprblue]{hyperref}

\def\confName{CVPR}
\def\confYear{2027}

\title{ClipFactor: Generative Video Compression with Shared Appearance and Compact Motion Latents}

\author{
Yuan Liu$^{1,*}$ \quad
Guo Lu$^{1}$ \quad
Jiameng Li$^{2}$ \quad
Yue Shi$^{3}$ \quad
Wenjun Zhang$^{1}$ \quad
Jiezhang Cao$^{1,\dagger}$
\\[0.6em]
{\small
\begin{tabular}{@{}c@{\qquad}c@{\qquad}c@{}}
$^{1}$Shanghai Jiao Tong University &
$^{2}$KU Leuven &
$^{3}$Shanghai Artificial Intelligence Laboratory 
\end{tabular}
}
}

\begin{document}

\setlength{\stripsep}{0pt} 

\maketitle
\begin{strip}
    \vspace{-0.7cm} 
    \centering
    \includegraphics[width=\textwidth,draft=false]{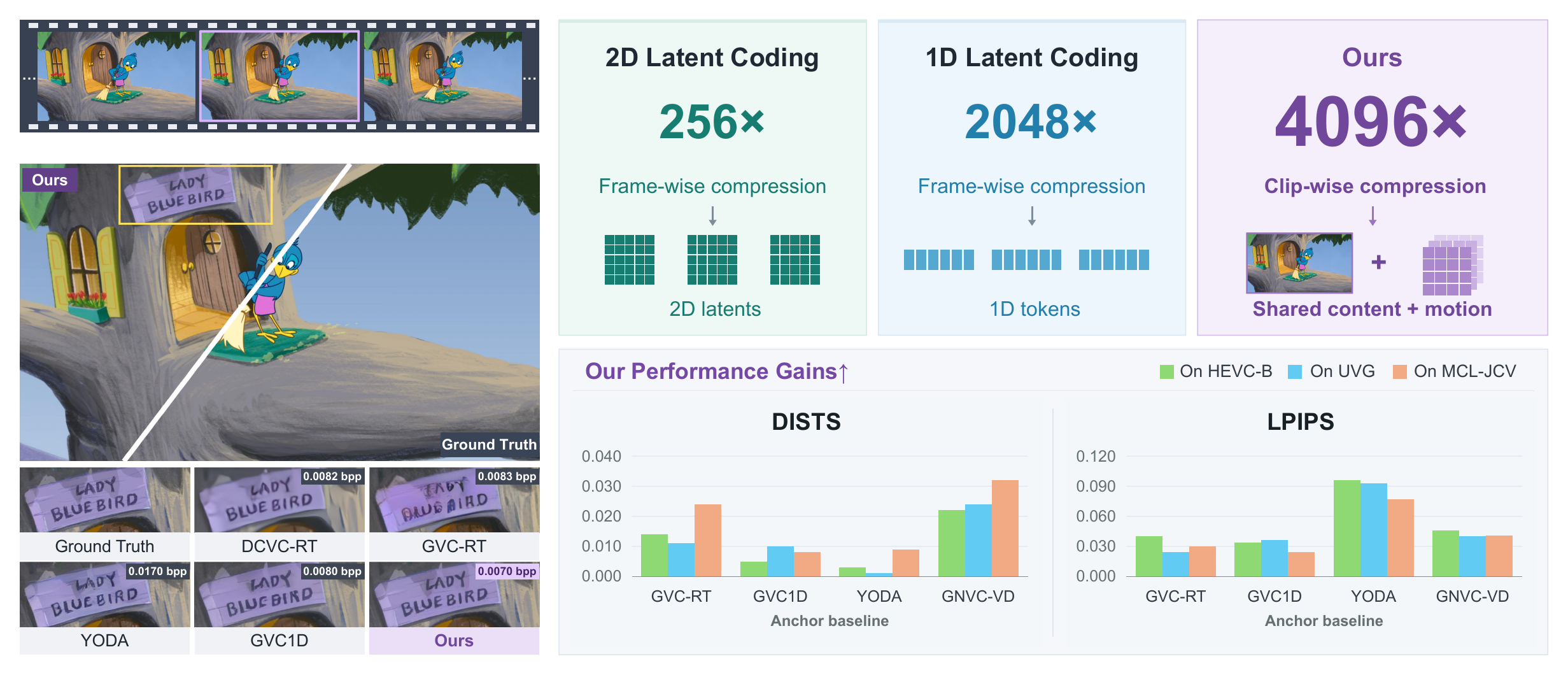}

    \captionsetup{type=figure,hypcap=false,skip=4pt}
    \caption{
        \textbf{Overview.}
        \figleft: ClipFactor preserves fine-grained textures and structural details at 0.0070 bits per pixel (bpp).
        \figright: Unlike frame-wise 2D
        latent or 1D token coding, ClipFactor leverages a reference frame to provide reusable appearance and a compact motion latent to capture temporal variations. ClipFactor achieves the best BD-metric of DISTS and LPIPS across all three datasets.
    }
    \label{fig:gvc_cm_overview}
\end{strip}

\begingroup
\patchcmd{\abstract}{\vspace*{12pt}}{\vspace*{6pt}}{}{}
\patchcmd{\endabstract}{\vspace*{12pt}}{\vspace*{6pt}}{}{}
\begin{abstract}
Achieving high perceptual quality at extremely low bitrates remains a fundamental challenge in video compression. Despite advances in generative priors, existing approaches still suffer from underutilized intra-clip and inter-clip redundancy.
First, the shared appearance within a clip is repetitively encoded, which leads to inefficient bit allocation. Second, the short-range temporal modeling across clips fails to capture long-term correlations, as motion encoding, appearance conditioning, and video reconstruction require different historical information.
We present ClipFactor, a clip-level generative video codec that encodes shared appearance once while representing temporal variations in an extremely compact latent space. Each 16-frame clip is coded using a compressed center-frame reference and a 3D spatiotemporal latent with \textbf{4,096 times fewer positions} than the original video. During reconstruction, cross-attention retrieves multi-scale appearance features from the reference to reconstruct the entire clip, enabling fine-grained visual details to be reused across frames. To further exploit inter-clip redundancy, decoupled temporal memories provide historical context for coding and reconstruction.
Extensive experiments on HEVC Class B, UVG, and MCL-JCV demonstrate superior perceptual rate–distortion performance, particularly below 0.01 bpp. On HEVC Class B, ClipFactor achieves \textbf{62.8\% and 41.0\% BD-rate savings} over GVC1D at matched LPIPS and DISTS, respectively. At 1080p, ClipFactor decodes in 0.098 seconds per frame, approximately twice as fast as GVC1D under the reported setup.
\end{abstract}
\par
\endgroup

\section{Introduction}
\label{sec:intro}
With the rapid growth of high-resolution video
content, efficient video compression has become
increasingly important for high-quality visual
communication under limited bandwidth.
Traditional video codecs
~\cite{hm1625,vtm170,ecm50} and
learned video compression methods
~\cite{lu2019dvc,li2021dcvc,sheng2022TCM,li2022DCVC_HEM,li2024dcvcfm,phung2025mh_LVC,jia2025dcvcrt,li2026dcvcuf} have achieved remarkable coding efficiency, yet often sacrifice fine-grained visual details at ultra-low bitrates~\cite{blau2019rlc}.
To address this limitation, recent generative
video compression methods
~\cite{qi2025glc,ma2025diffvc,xue2026s2vc,mao2026gnvcvd,li2026yoda,dang2026gvcrt,zheng2026gvc1d}
leverage powerful generative priors to improve perceptual reconstruction. Nevertheless, achieving high perceptual quality with extremely limited bit budgets remains challenging, calling for more efficient video representations.

Despite recent advances, effectively exploiting spatio-temporal redundancy remains challenging at two levels. First, intra-clip redundancy is insufficiently exploited. Neighboring frames typically share substantial appearance information, including scene structures, object appearances, and fine textures. However, frame-level latent coding can repeatedly represent such shared content, leading to inefficient bit allocation. Although compact latent coding \cite{zheng2026gvc1d}, chunk-level compression \cite{li2026dcvcuf}, and content-motion decomposition \cite{li2025bitrate,yu2024efficient} have been explored, efficiently reusing shared appearance to enable extremely compact video representations remains an important challenge. Second, inter-clip redundancy is not fully utilized. Visual content and motion patterns often persist across consecutive clips. While existing methods exploit temporal contexts \cite{jia2025dcvcrt,li2026dcvcuf,qi2025glc,yang2020learning,zheng2026gvc1d}, motion encoding, entropy modeling, and video reconstruction may benefit from different historical information, making effective cross-clip information reuse challenging. These limitations motivate a key question: \textit{How can we achieve extremely compact video representations while preserving fine-grained visual details at ultra-low bitrates?}

\begin{figure}[t]
    \centering
    \vspace{-4mm}
   \includegraphics[
    width=\columnwidth,
    draft=false,
    trim=128bp 75bp 302bp 32bp,
    clip
]{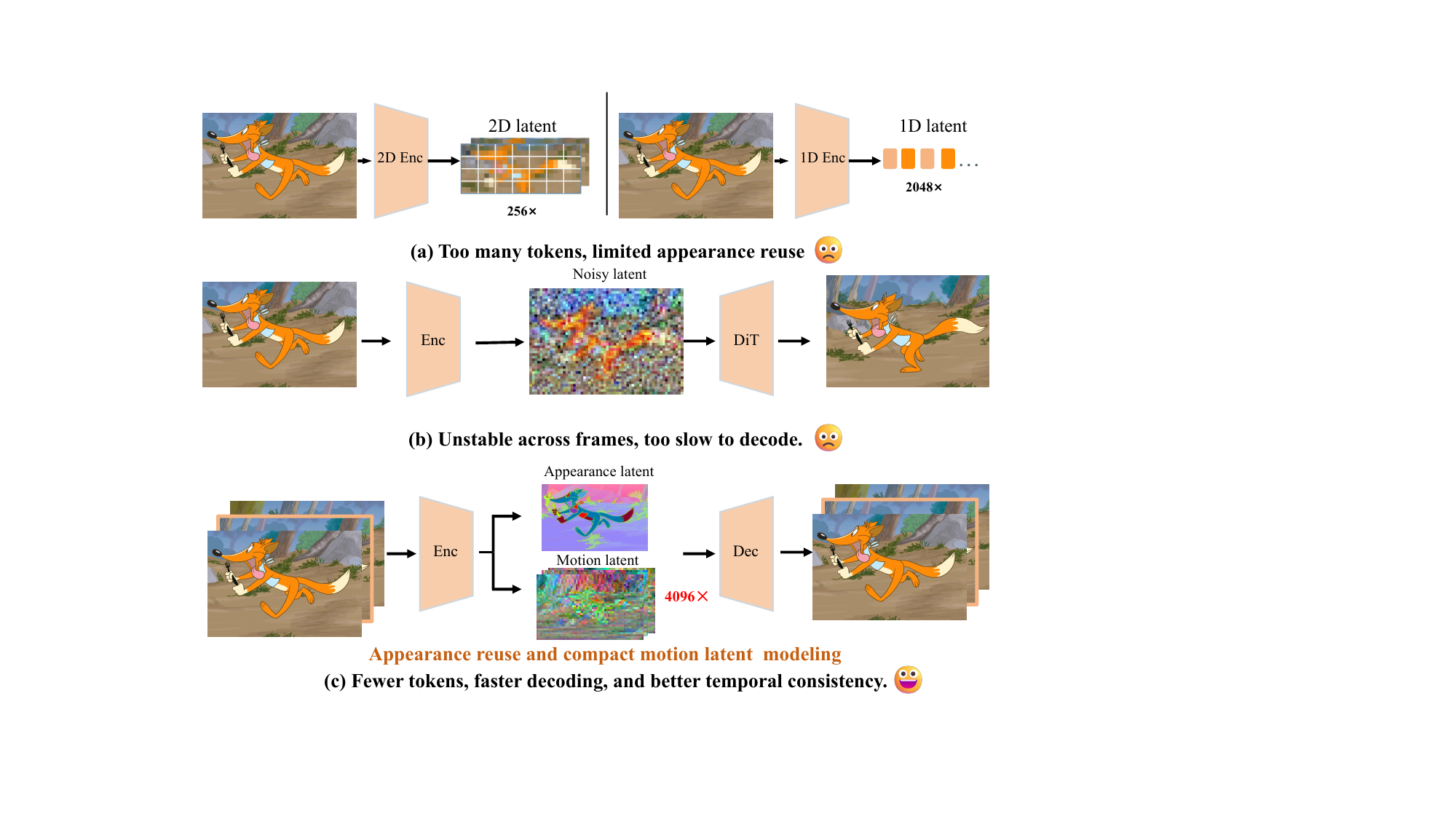}
\vspace{-0.7cm}
    \caption{\textbf{Comparison of video compression approaches.} 
\captiona~Frame-level codecs use 2D/1D latents with limited appearance reuse.
\captionb~Diffusion codecs suffer from temporal inconsistency and denoising overhead.
\captionc~ClipFactor combines shared appearance with 3D motion latents for compact \textit{clip-level} compression. 
}
\vspace{-0.6cm}
\label{fig:coding_comparison}
\end{figure}

To address these challenges, we propose ClipFactor, a generative video compression framework that combines extremely compact content-motion coding with cross-clip context modeling. Inspired by content-conditioned video representations~\cite{tian2025reducio}, ClipFactor represents each 16-frame clip using a compressed center-frame reference and an extremely compact 3D motion latent, as illustrated in Fig.~\ref{fig:coding_comparison}\captionc. The motion latent contains {4,096 times fewer spatio-temporal positions} than the original video. Rather than repeatedly encoding shared appearance across frames, ClipFactor preserves it in a compressed reference and extracts multi-scale appearance features through an Appearance Decoder \cite{rombach2022ldm}. These features are dynamically reused by a generative video decoder through cross-attention, enabling fine-grained detail reconstruction from the compact motion representation. Both appearance and motion representations are integrated into a practical compression pipeline through quantization and entropy coding \cite{balle2016end}.

To further exploit inter-clip redundancy, ClipFactor introduces decoupled temporal memories that provide tailored historical contexts for encoding, entropy modeling, and reconstructtion. By jointly leveraging intra-clip appearance reuse and inter-clip temporal dependencies, ClipFactor improves coding efficiency while maintaining perceptual quality and temporal coherence. Extensive experiments on HEVC Class B, UVG, and MCL-JCV demonstrate that our proposed ClipFactor achieves state-of-the-art perceptual rate–distortion performance, delivering substantial bitrate savings and efficient decoding at ultra-low bitrates.

In summary, our main contributions are as follows:
\begin{itemize}
\vspace{2mm}
\item We introduce ClipFactor, a generative video compression framework that factorizes each clip into a shared appearance reference and an extremely compact motion latent. By encoding shared appearance only once per clip, ClipFactor reduces redundant information coding and enables a \textbf{4,096-fold reduction} in the number of spatiotemporal latent positions while preserving high perceptual quality.

\vspace{2mm}
\item We develop an appearance-conditioned generative decoder that dynamically retrieves multi-scale reference features through cross-attention, enabling fine-grained detail reconstruction from highly compact motion representations. Furthermore, decoupled temporal  memories provide tailored historical contexts for encoding, entropy modeling, and reconstruction, effectively exploiting redundancy across consecutive clips.
\vspace{2mm}
\item ClipFactor achieves state-of-the-art perceptual rate–distortion performance across HEVC Class B, UVG, and MCL-JCV. On HEVC Class B, it delivers \textbf{62.8\% and 41.0\% BD-rate savings} over GVC1D in LPIPS and DISTS, respectively, while achieving approximately \textbf{2× faster} decoding than GVC1D at 1080p.
\end{itemize}

\section{Related Work}
\label{sec:related_work}
\label{sec:formatting}

\textbf{Learned Video Compression.}
Early learned video codecs, such as DVC~\cite{lu2019dvc} and SSF~\cite{agustsson2020ssf}, jointly optimize motion-related representations and residual information under a rate-distortion objective. Subsequent works further explore learned representations and coding architectures. FVC~\cite{hu2021fvc} performs motion compensation and residual coding in the feature space, while ELF-VC~\cite{rippel2021elfvc} introduces an efficient flexible-rate coding framework. DCVC~\cite{li2021dcvc} later introduced feature-domain contextual information, shifting learned video compression from explicit predictive coding toward conditional coding. Subsequent DCVC variants further improved temporal context modeling, rate control, and runtime efficiency~\cite{li2023dcvcdc,li2024dcvcfm}. Alternative architectures have also been explored, including transformer-based latent modeling in VCT~\cite{mentzer2022vct} and hierarchical predictive coding in DHVC~\cite{lu2024dhvc}. Among recent methods, DCVC-RT~\cite{jia2025dcvcrt} achieves real-time coding through implicit temporal modeling, while DCVC-UF~\cite{li2026dcvcuf} improves compression efficiency with chunk-level joint coding and parallel reconstruction. However, these codecs are still primarily optimized for distortion-oriented objectives, which often leads to the loss of fine textures and high-frequency details at ultra-low bitrates, producing perceptually over-smoothed reconstructions~\cite{qi2025glc}. To address this limitation, our proposed ClipFactor focuses on perceptual reconstruction and leverages generative priors to recover more realistic visual details under highly constrained bit budgets.

\vspace{1mm}
\noindent\textbf{Perceptual Compression with Generative Priors.}
Generative priors improve perceptual compression by synthesizing visually plausible details under constrained bit budgets. In image compression, adversarial learning and generative latent coding have demonstrated promising perceptual quality at low bitrates~\cite{mentzer2020hfimage,jia2024glc_image}, while diffusion-based approaches explore reconstruction realism, fidelity, and decoding efficiency~\cite{careil2024tic,zhang2025stablecodec,jia2026cod}. Extending these advances to video requires effective temporal modeling to maintain coherent reconstruction across frames. Early perceptual video codecs incorporate adversarial learning for detail synthesis and temporal propagation~\cite{mentzer2022ganvc,yang2022plvc}. Subsequent approaches explore generative latent coding and diffusion-based refinement~\cite{qi2025glc,ma2025diffvc,mao2026gnvcvd}, with recent efforts emphasizing single-step or real-time reconstruction~\cite{xue2026s2vc,li2026yoda,dang2026gvcrt}. Representation design has also attracted attention: GVC1D~\cite{zheng2026gvc1d} combines compact 1D latent tokens with long-term memory to reduce spatial and temporal redundancy. Our work focuses on explicit clip-level content-motion coding, representing each clip with a compressed center frame and complementary motion latents. Branch-specific recurrent memory further supports shared appearance reuse within clips and historical information propagation across consecutive clips.

\vspace{1mm}
\noindent\textbf{Factorized Video Representations.}
Visual representation learning explores compact latent spaces and structured organization of spatial and temporal information. Generative image tokenizers learn spatially structured latents or compact one-dimensional token sequences~\cite{esser2021taming,yu2024titok,kim2025ta_titok}, while video tokenizers such as MAGVIT~\cite{yu2023magvit} extend discrete tokenization to the spatio-temporal domain. Another line of work separates shared appearance from dynamic motion. MoCoGAN~\cite{tulyakov2018mocogan} explores this decomposition for video generation, while REDUCIO~\cite{tian2025reducio} represents a video using a content image and highly compressed motion latents, enabling efficient reuse of appearance information across frames.

These works suggest that video information does not need to be represented uniformly across space and time. However, such factorized representations are primarily developed for video generation. In contrast, we revisit video factorization from a compression perspective. Instead of repeatedly allocating bits to similar appearance information across frames, we organize each clip around a shared appearance representation and compact spatio-temporal variations, providing a more compression-efficient representation for ultra-low-bitrate generative reconstruction.

\begin{figure*}[ht]
\centering
\includegraphics[width=\textwidth,draft=false]{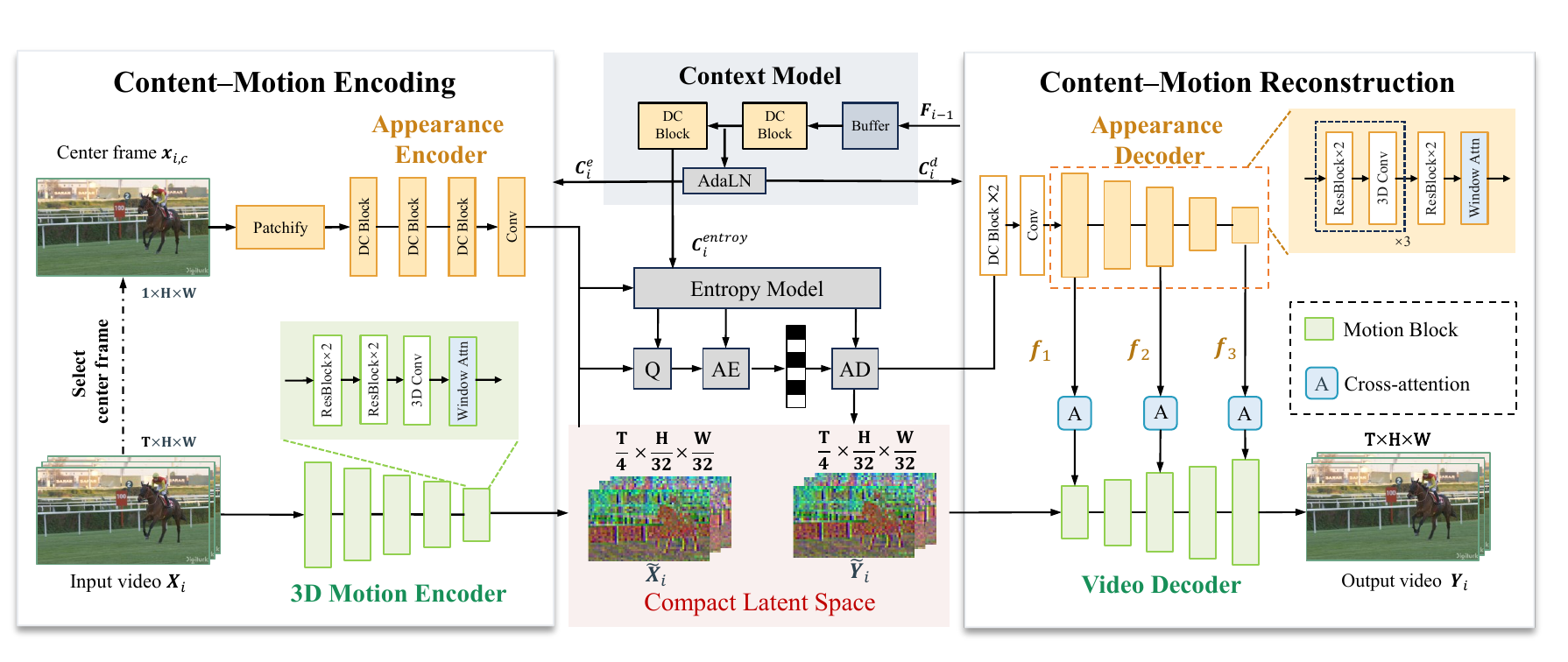}
    \vspace{-0.6cm}
    \caption{
        \textbf{ClipFactor architecture.}
        \figleft: The Appearance Encoder extracts shared appearance from center frame \(\vx_{i,c}\), then 3D Motion Encoder maps the input clip \(\mX_i\) to a compact motion latent \(\tilde{\mX}_i\).
         \figright: The video decoder reconstructs \(\mY_i\) from the decoded motion latent \(\tilde{\mY}_i\), integrating appearance features \(\vf_1\), \(\vf_2\), and \(\vf_3\) at three scales via cross-attention.
        \figtop: The context model uses decoupled temporal memory \(\mC_i^r\) to guide encoding, entropy modeling, and reconstruction.
        (Q: quantization, AE: arithmetic encoding, AD: arithmetic decoding)
    }
    \label{fig:pipeline}
\end{figure*}

\section{Proposed Method}

ClipFactor represents a video clip using a shared appearance reference and an extremely compact motion latent. This factorization allows recurring visual details to be reused across frames, concentrating the motion representation on frame-dependent variations. As illustrated in Fig.~\ref{fig:pipeline}, we divide a video into non-overlapping clips \(\mX_i=\{\vx_{i,t}\}_{t=1}^{T}\), where \(\vx_{i,t}\in\mathbb{R}^{3\times H\times W}\) and \(T=16\). Each clip is jointly encoded into a compact 3D motion latent (Section~\ref{sec:motion}), while its center frame \(\vx_{i,c}\) is separately compressed to provide reusable appearance features (Section~\ref{sec:appearance}). Branch-specific recurrent memory extends temporal reuse across clips by supporting latent coding, entropy modeling, and generative reconstruction (Section~\ref{sec:context}).

\subsection{Extremely Compact Motion Coding}
\label{sec:motion}
\label{sec:Clip-level Content-motion Codin}
\label{sec:Coding}

The key to compact motion coding is to reduce the need to repeatedly encode shared appearance. With rich spatial information supplied by the appearance branch, the motion latent can devote its capacity to variations needed to reconstruct the full clip. We therefore encode all 16 frames jointly, exploiting their spatiotemporal redundancy within a single representation.

\vspace{1mm}
\noindent\textbf{Compact 3D Representation.}
As illustrated in Fig.~\ref{fig:pipeline} (left), the 3D Motion Encoder maps the input clip to a latent with a spatiotemporal grid of size \(\frac{T}{4}\times\frac{H}{32}\times\frac{W}{32}\):
\begin{equation}
\tilde{\mX}_i = \mathcal{E}_{\mathrm{motion}}\bigl(\mX_i\bigr),
\label{eq:motion_encoder}
\end{equation}
where \(\mathcal{E}_{\mathrm{motion}}\) denotes the 3D Motion Encoder. This reduces the number of spatiotemporal positions by a factor of \(4096\) relative to the input clip.  Such a compact representation is enabled by reconstructing the clip jointly from the motion latent and the separately decoded appearance features, as described in Section~\ref{sec:appearance}.

To compress the 3D motion latent, we fold the temporal dimension of the 3D motion latent into channels and adapt the entropy coding design of DCVC-UF~\cite{li2026dcvcuf}, using a hyperprior together with temporal and spatial-channel contexts. After entropy decoding, we restore the original 3D layout to obtain \(\tilde{\mY}_i\).

We combine window-based self-attention~\cite{liu2021swin} with full-map convolutions to accommodate different spatial resolutions. Attention is computed within feature windows corresponding to \(256\times256\) spatial regions of the input video, while convolutions propagate information across window boundaries. Keeping the attention window size fixed at each feature scale controls the computational cost as the input resolution increases.

\subsection{Shared Appearance Reuse}
\label{sec:appearance}
\label{sec:appearance_analysis}

The appearance branch provides a common visual reference for all frames in a clip. We use the center frame to represent shared scene structure, object appearance, and fine textures, and reuse its decoded features throughout reconstruction. Encoding this reference once per clip reduces repeated appearance encoding and supports the extremely compact motion representation in Section~\ref{sec:motion}.

\vspace{1mm}
\noindent\textbf{Appearance Coding.}
We design an appearance coding network following the design principles of DCVC-RT~\cite{jia2025dcvcrt} to compress one center frame per clip. As illustrated in Fig.~\ref{fig:pipeline} (right), the decoded appearance feature \(\tilde{\vy}_{i,c}\) is processed by an SD-VAE-based Appearance Decoder~\cite{rombach2022ldm} to produce three spatially compressed feature maps:
\begin{equation}
\{\vf_\ell\}_{\ell=1}^{3}
= \mathcal{D}_{\mathrm{app}}\bigl(\tilde{\vy}_{i,c}\bigr),
\label{eq:appearancedecoder}
\end{equation}
where \(\mathcal{D}_{\mathrm{app}}\) denotes the Appearance Decoder. These multiscale features are conditioned on appearance information retained from preceding clips through the recurrent memory described in Section~\ref{sec:context}. Since they are derived from decoded information, the features require no additional transmission.

\begin{figure*}[!t]
\centering
\includegraphics[width=\textwidth,draft=false]{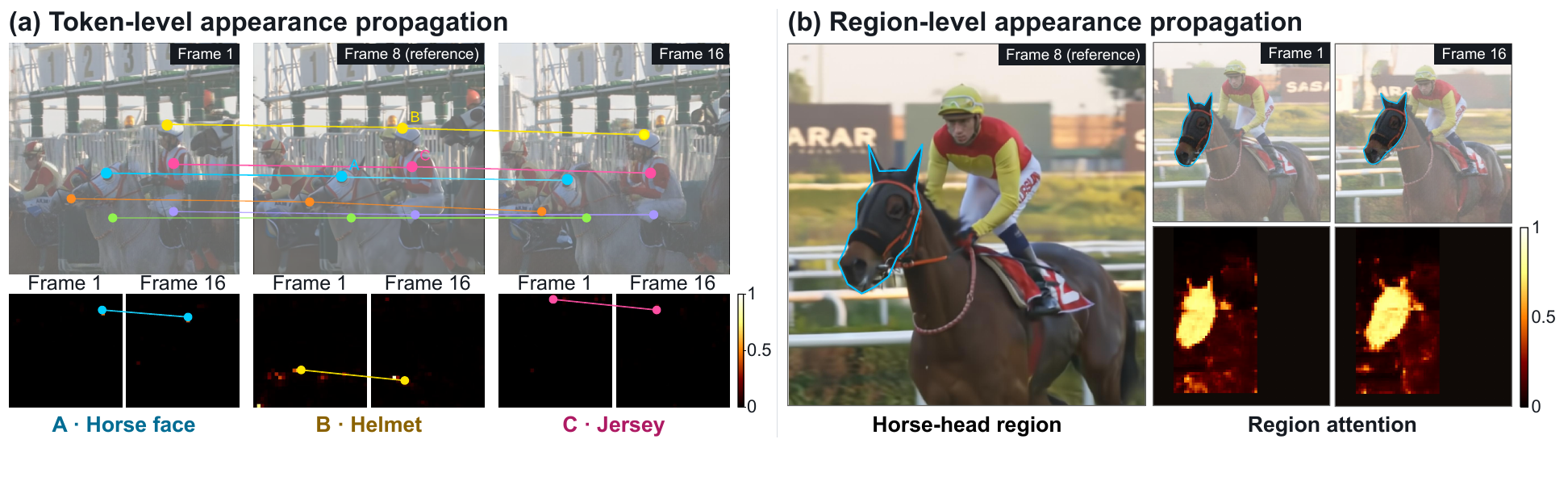}
\vspace{-0.6cm}
\caption{\textbf{Appearance reuse.}
\captiona: \textbf{Token-level correspondence.} Reference tokens remain associated with corresponding object parts across frames. We link reference tokens to their attention peaks \figtop, and show the peak attention locations across frames \figbottom.
\captionb: \textbf{Region-level correspondence.} Cross-attention aggregated over the horse's head in the reference frame \figleft~remains concentrated on the corresponding region in reconstructed frames \figright, despite changes in position and pose.}
\label{fig:app}
\end{figure*}

\vspace{1mm}
\noindent\textbf{Multi-Scale Appearance Fusion.}
The Video Decoder fuses the decoded motion representation with the shared appearance features through cross-attention~\cite{vaswani2017attention} at three scales:
\begin{equation}
\mY_i = \mathcal{D}_{\mathrm{video}}
\bigl(\tilde{\mY}_i,\{\vf_\ell\}_{\ell=1}^{3}\bigr),
\label{eq:video}
\end{equation}
where \(\mathcal{D}_{\mathrm{video}}\) denotes the Video Decoder and \(\mY_i\) is the reconstructed clip. Cross-attention allows Video Decoder features to retrieve relevant appearance cues as objects move, without requiring fixed spatial correspondences to the reference frame. The shared reference supplies reusable visual details, while the motion representation guides their use across the clip. The total bitrate includes the appearance and motion streams and all required side information.

\vspace{1mm}
\noindent\textbf{Analysis of Appearance Reuse.}
To illustrate this mechanism, Fig.~\ref{fig:app} visualizes cross-attention at both the token and region levels. At the token level, attention associated with the horse's face, the rider's helmet, and the rider's jersey remains concentrated on the corresponding parts as they move across frames. At the region level, attention aggregated over reference tokens in the horse's head continues to focus on the corresponding region despite changes in position and pose. These qualitative observations support the use of a single center frame as a reusable appearance reference and help explain how the decoder can recover detailed frames from a highly compact motion latent.

\subsection{ Long-Term Context Learning}
\label{sec:context}

To extend temporal reuse beyond individual clips, we introduce decoupled temporal memory that preserves historical information for latent coding, entropy modeling, and generative reconstruction. Building on recurrent feature propagation in neural video compression~\cite{yang2020learning,qi2024ltcg,jia2025dcvcrt,li2026dcvcuf}, our context model recursively summarizes preceding clips, allowing the current clip to benefit from a longer temporal history.

\begin{figure*}[t]
\centering
\includegraphics[draft=false,width=\textwidth]{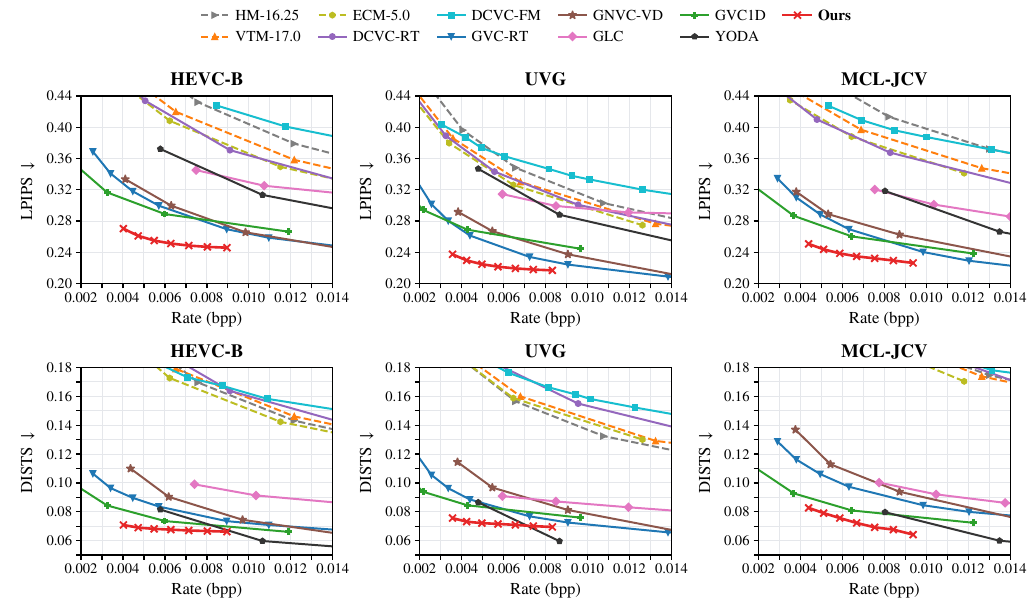}
\caption{
\textbf{Perceptual rate-distortion comparisons
on HEVC Class B~\cite{flynn2013hevc},
UVG~\cite{mercat2020uvg}, and
MCL-JCV~\cite{wang2016mcljcv}},
with a particular focus on the \textbf{ultra-low} bitrate
regime (\textbf{below 0.01 bpp}).
We evaluate perceptual quality using LPIPS and DISTS.
ClipFactor consistently achieves superior perceptual
rate-distortion performance, outperforming
conventional codecs ( HM, ECM and VTM),
learned codecs (DCVC-FM~\cite{li2024dcvcfm}
and DCVC-RT~\cite{jia2025dcvcrt}),
and generative codecs (GLC-Video~\cite{qi2025glc}, GVC-RT~\cite{dang2026gvcrt},
GVC1D~\cite{zheng2026gvc1d}, GNVC-VD~\cite{mao2026gnvcvd}
and YODA~\cite{li2026yoda}).
}
\label{fig:result1}
\end{figure*}

\vspace{1mm}
\noindent\textbf{Decoupled Temporal Memory.}
We maintain an independent memory state \(\mC_i^r\) for each branch \(r\in\{\mathrm{e},\mathrm{entropy},\mathrm{d}\}\), corresponding to latent encoding, entropy modeling, and video reconstruction, respectively. Before processing clip \(i\), the context model updates the memory by combining the previous state \(\mC_{i-1}^r\) with branch-specific features \(\mF_{i-1}\) retained from clip \(i-1\):
\begin{equation}
\mC_i^r = \operatorname{ContextModel}
\bigl(\mF_{i-1}, \mC_{i-1}^r\bigr).
\label{eq:memory}
\end{equation}
The updated state \(\mC_i^r\) incorporates historical information accumulated in \(\mC_{i-1}^r\), providing temporal context for the current clip. Maintaining independent memory states allows each branch to retain information tailored to its role.

We inject temporal context \(\mC_i^r\)  into encoding and reconstruction features through spatially adaptive residual modulation~\cite{park2019spade}. The modulation output layers are zero-initialized to preserve an identity mapping at initialization~\cite{Zhang2023ControlNet}. Temporal context also conditions the motion entropy model.

After each clip, memory writers retain spatially aligned appearance features \(\{\vf_\ell\}_{\ell=1}^{3}\) and context-conditioned decoder features for respective branches. Decoder-side memories are reproduced from decoded information without additional transmission. Recurrent updates propagate historical context across clips without storing all past feature maps.

\vspace{1mm}
\noindent\textbf{Training for Long-Term Reuse.}
We train ClipFactor in three stages, as detailed in the supplementary material. During long-sequence fine-tuning, we preserve the computational graph of memory states across consecutive clips, allowing reconstruction losses from later clips to jointly optimize historical representations and recurrent memory updates. This encourages the memory to retain temporal information that benefits subsequent reconstruction.

\section{Experiments}

\subsection{Setup}
\label{sec:experimental_setup}

\vspace{1mm}
\noindent\textbf{Evaluation.}
We evaluate ClipFactor on three standard video compression
benchmarks: HEVC Class B~\cite{flynn2013hevc},
UVG~\cite{mercat2020uvg}, and
MCL-JCV~\cite{wang2016mcljcv}.
All experiments follow a low-delay coding configuration
.
We measure bitrate in bits per pixel (bpp) and assess perceptual quality using LPIPS~\cite{zhang2018unreasonable} and DISTS~\cite{ding2020image}. We report BD-rate and BD-metric~\cite{bjontegaard2001calculation} for both perceptual metrics. The main paper presents qualitative comparisons of temporal consistency, and the supplementary material provides FloLPIPS~\cite{danier2022flolpips} rate-distortion curves and additional results of LPIPS-Alex~\cite{zhang2018unreasonable}, PSNR, and MS-SSIM~\cite{wang2003multiscale} for full comprehension.

\vspace{1mm}
\noindent\textbf{Baselines.}
We compare ClipFactor against (i) traditional codecs: HM-16.25~\cite{hm1625},
VTM-17.0~\cite{vtm170}, and
ECM-5.0~\cite{ecm50}, (ii) learned video codecs: distortion-oriented DCVC-FM~\cite{li2024dcvcfm} and
DCVC-RT~\cite{jia2025dcvcrt}, generative GLC-Video~\cite{qi2025glc},
GVC-RT~\cite{dang2026gvcrt}, 
GNVC-VD~\cite{mao2026gnvcvd}, GVC1D~\cite{zheng2026gvc1d},
and YODA~\cite{li2026yoda}.

\vspace{1mm}
\noindent\textbf{Implementation.}
Our model is trained on OpenVid-HD~\cite{nan2025openvid}
following a three-stage strategy.
During rate-constrained training, we optimize a
variable-rate model with the rate-distortion objective
$\mathcal{L} = R + \lambda D$,
where $R$ denotes the estimated bitrate and $D$
represents the reconstruction distortion.
To accommodate different bitrate operating points,
$\lambda$ is uniformly sampled from a set of eight
logarithmically spaced values in $[0.056, 1.2]$.
Further details are provided in the supplementary material .

\begin{figure*}[t]
    \centering
    \includegraphics[
        draft=false,
        width=\textwidth
    ]{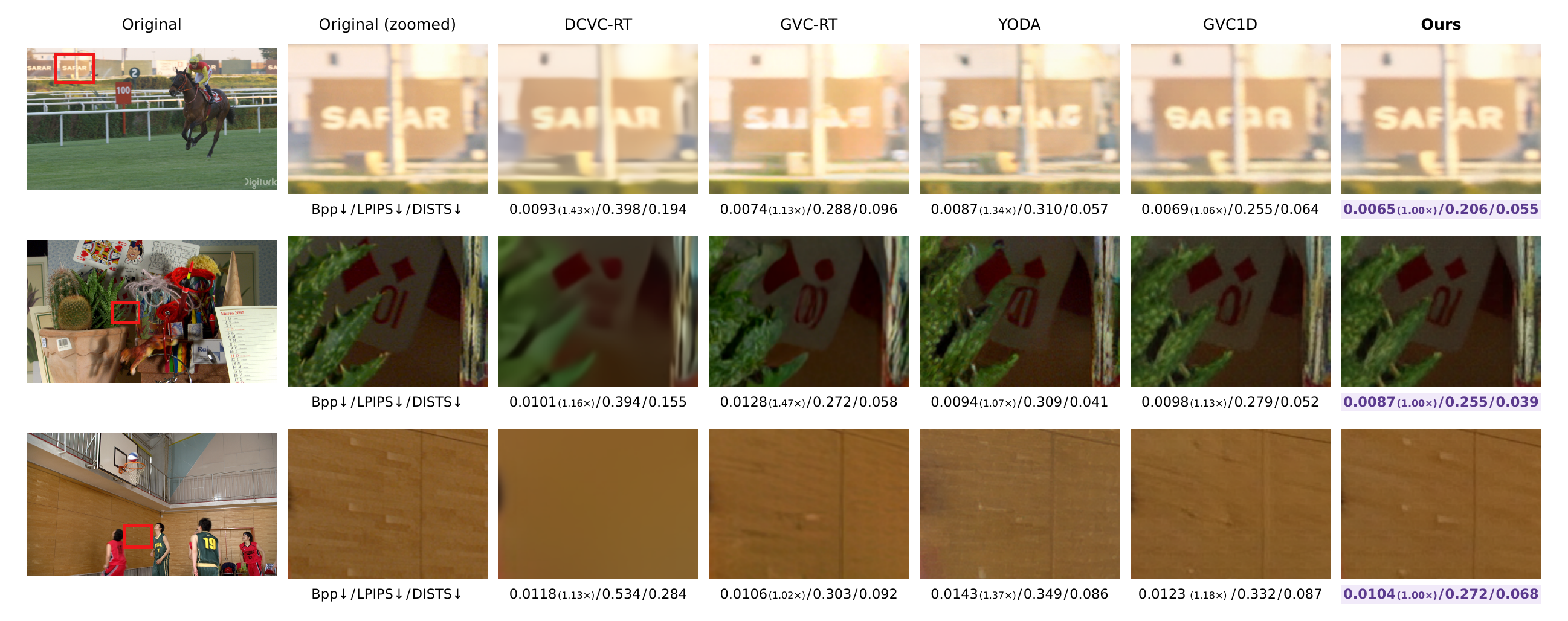}
\caption{
\textbf{Qualitative comparisons at ultra-low bitrates.}
Compared with existing learned and generative codecs,
ClipFactor better preserves fine structural details
and produces more visually faithful reconstructions.
}
    \label{fig:result_compare1}
\end{figure*}

\subsection{Main Results}
\label{sec:experimental_results}

\vspace{1mm}
\noindent\textbf{Quantitative Evaluation.}
Fig.~\ref{fig:result1} compares perceptual rate-distortion performance on HEVC Class B, UVG, and MCL-JCV at bitrates below 0.01 bpp. 
Table~\ref{tab:gnvcvd_anchor_bd} compares ClipFactor with each listed baseline on HEVC Class B, UVG, and MCL-JCV. Across all comparisons, ClipFactor achieves BD-metric gains of 0.001-0.032 in DISTS and 0.024-0.096 in LPIPS. 
At a given bitrate, the decoded center frame provides a stable appearance reference, helping the generative decoder preserve scene-specific textures and structures as the decoded motion guides reconstruction across frames. Reusing this reference also improves coding efficiency. ClipFactor encodes shared appearance once per clip and uses a compact motion latent to represent temporal variations. Across clips, the recurrent memory further reduces coding cost by providing previously decoded context for entropy modeling. At comparable perceptual quality, ClipFactor achieves state-of-the-art rate-perception performance on HEVC Class B, UVG, and MCL-JCV. Additional rate-distortion curves for PSNR, MS-SSIM, LPIPS-Alex, and FID are provided in the supplementary material.

\vspace{1mm}
\noindent\textbf{Qualitative Evaluation.}
Fig.~\ref{fig:result_compare1} compares reconstructions on MCL-JCV at ultra-low bitrates. DCVC-RT smooths out fine textures and edges, while GVC1D and YODA recover plausible textures but occasionally distort local structures. ClipFactor better preserves details such as sign lettering and wall seams at lower bitrates in the examples shown. By separating shared appearance from motion, ClipFactor encodes recurring appearance details once per clip, leaving more of a given bitrate budget to represent changes across frames. The decoded center frame feature also provides a consistent appearance reference throughout the clip. Guided by decoded motion, the generative decoder reuses these appearance cues as objects move, helping preserve textures, colors, and object boundaries under a tight bitrate budget.

\begin{table}[t]
    \centering
    \caption{
        Performance on HEVC-B, UVG, and MCL-JCV datasets
        (BD-metric, BD-rate).
        Each row compares Ours with the listed baseline as the anchor.
        N/A indicates no common quality interval.
    }
    \label{tab:gnvcvd_anchor_bd}
    \footnotesize
    \setlength{\tabcolsep}{2pt}
    \renewcommand{\arraystretch}{1.10}

    \begin{tabularx}{\columnwidth}{
        @{}l
        *{4}{>{\centering\arraybackslash}X}
        @{}
    }
        \hline
        Baseline & DISTS & BD-rate (\%) & LPIPS & BD-rate (\%) \\
        \hline
        \multicolumn{5}{l}{\textit{HEVC-B} \cite{flynn2013hevc}} \\
        \hline
        GNVC-VD ~\cite{mao2026gnvcvd} & 0.022 & -52.9 & 0.046 & -51.7 \\
        GVC-RT ~\cite{dang2026gvcrt}  & 0.014 & -56.9 & 0.040 & -52.2 \\
        GVC1D ~\cite{zheng2026gvc1d}  & 0.005 & -41.0 & 0.034 & -62.8 \\
        YODA ~\cite{li2026yoda}    & 0.003 & -26.1 & 0.096 & -80.7 \\
        \hline

        \multicolumn{5}{l}{\textit{UVG} \cite{mercat2020uvg}} \\
        \hline
        GNVC-VD ~\cite{mao2026gnvcvd} & 0.024 & -55.5 & 0.040 & -54.3 \\
        GVC-RT ~\cite{dang2026gvcrt}  & 0.011 & -43.8 & 0.024 & -43.1 \\
        GVC1D ~\cite{zheng2026gvc1d}   & 0.010 & N/A   & 0.036 & N/A   \\
        YODA ~\cite{li2026yoda}    & 0.001 & -12.2 & 0.093 & -82.6 \\
        \hline

        \multicolumn{5}{l}{\textit{MCL-JCV} \cite{wang2016mcljcv}} \\
        \hline
        GNVC-VD ~\cite{mao2026gnvcvd} & 0.032 & -56.4 & 0.041 & -50.9 \\
        GVC-RT ~\cite{dang2026gvcrt}  & 0.024 & -60.9 & 0.030 & -38.7 \\
        GVC1D ~\cite{zheng2026gvc1d}   & 0.008 & -33.8 & 0.024 & -50.0\\
        YODA ~\cite{li2026yoda}    & 0.009 & -25.9 & 0.077 & -70.9 \\
        \hline
    \end{tabularx}
    \vspace{0.3cm}
\end{table}

\subsection{Ablation Study}
\label{sec:experimental_ablation}
We conduct ablation studies on entropy modeling, decoupled temporal memory and reference conditioning to assess their contributions to ClipFactor.

\vspace{1mm}
\noindent\textbf{Entropy Modeling.}
Table~\ref{tab:ablation} reports component ablations using the full model (3) as the anchor.
Adding the entropy model (EM) to the baseline (1) yields setting (2), reducing BD-rate increases from 62.5\%, 61.2\%, and 54.6\% to 15.7\%, 28.1\%, and 19.3\% on HEVC-B, UVG, and MCL-JCV, respectively.
These gains demonstrate the importance of effective latent probability modeling.

\vspace{1mm}
\noindent\textbf{Decoupled Temporal Memory.}
Incorporating decoupled temporal memory into setting (2) yields the full model (3).
The comparison between these two settings in Table~\ref{tab:ablation} shows consistent bitrate savings across all three datasets, demonstrating the benefit of reusing temporal context across clips.

\begin{table}[!t]
    \centering
    \caption{Component ablation measured by BD-rate (\%) using LPIPS, with the full model (3) as the anchor. EM: entropy model; Memory: decoupled temporal memory.}
    \label{tab:ablation}
    \footnotesize
    \setlength{\tabcolsep}{3pt}
    \renewcommand{\arraystretch}{1.05}
    \begin{tabular}{@{}ccc|ccc@{}}
        \toprule
        Setting & EM & Memory & HEVC-B ~\cite{flynn2013hevc} & UVG ~\cite{mercat2020uvg} & MCL-JCV ~\cite{wang2016mcljcv} \\
        \midrule
        (1) & $\times$ & $\times$ & 62.5\% & 61.2\% & 54.6\% \\
        (2) & $\checkmark$ & $\times$ & 15.7\% & 28.1\% & 19.3\% \\
        (3) & $\checkmark$ & $\checkmark$
            & 0.0\% & 0.0\% & 0.0\% \\
        \bottomrule
    \end{tabular}
\end{table}

\vspace{1mm}
\noindent\textbf{Reference Conditioning.}
We compare four reference inputs: the first frame, a randomly selected frame, the center frame, and Gaussian noise.
Table~\ref{tab:reference_bd_metric} reports BD-LPIPS and BD-DISTS relative to the center-frame setting, which consistently performs best across all three datasets.
Replacing the entire reference RGB input with Gaussian noise, while retaining the same transmitted reference and motion bit budgets as Center, causes substantially greater degradation, highlighting the importance of informative appearance conditioning.


\begin{table}[t]
\centering
\caption{Reference ablation measured by BD-LPIPS and BD-DISTS relative to Center (ours).
Positive values indicate higher LPIPS or DISTS for the variant over the common bitrate range.}
\label{tab:reference_bd_metric}
\setlength{\tabcolsep}{4pt}
\renewcommand{\arraystretch}{1.12}
\resizebox{\columnwidth}{!}{%
\begin{tabular}{@{}lrrrrrr@{}}
\toprule
\multirow{2}{*}{Reference}
& \multicolumn{2}{c}{HEVC-B ~\cite{flynn2013hevc}}
& \multicolumn{2}{c}{UVG ~\cite{mercat2020uvg}}
& \multicolumn{2}{c}{MCL-JCV ~\cite{wang2016mcljcv}} \\
\cmidrule(lr){2-3}
\cmidrule(lr){4-5}
\cmidrule(lr){6-7}
& LPIPS$\downarrow$ & DISTS$\downarrow$
& LPIPS$\downarrow$ & DISTS$\downarrow$
& LPIPS$\downarrow$ & DISTS$\downarrow$ \\
\midrule
First
& +0.0412 & +0.0097
& +0.0203 & +0.0075
& +0.0264 & +0.0123 \\
Random
& +0.0313 & +0.0075
& +0.0129 & +0.0040
& +0.0155 & +0.0065 \\
Gaussian noise
& +0.4442 & +0.3782
& +0.5347 & +0.3916
& +0.4652 & +0.3606 \\
\midrule
\textbf{Center (ours)}
& \textbf{0.0000} & \textbf{0.0000}
& \textbf{0.0000} & \textbf{0.0000}
& \textbf{0.0000} & \textbf{0.0000} \\
\bottomrule
\end{tabular}%
}
\end{table}

\vspace{0.3cm}
\subsection{Further Study}
\label{sec:further study}

\begin{figure}[t]
    \centering
    \includegraphics[draft=false, width=\columnwidth]{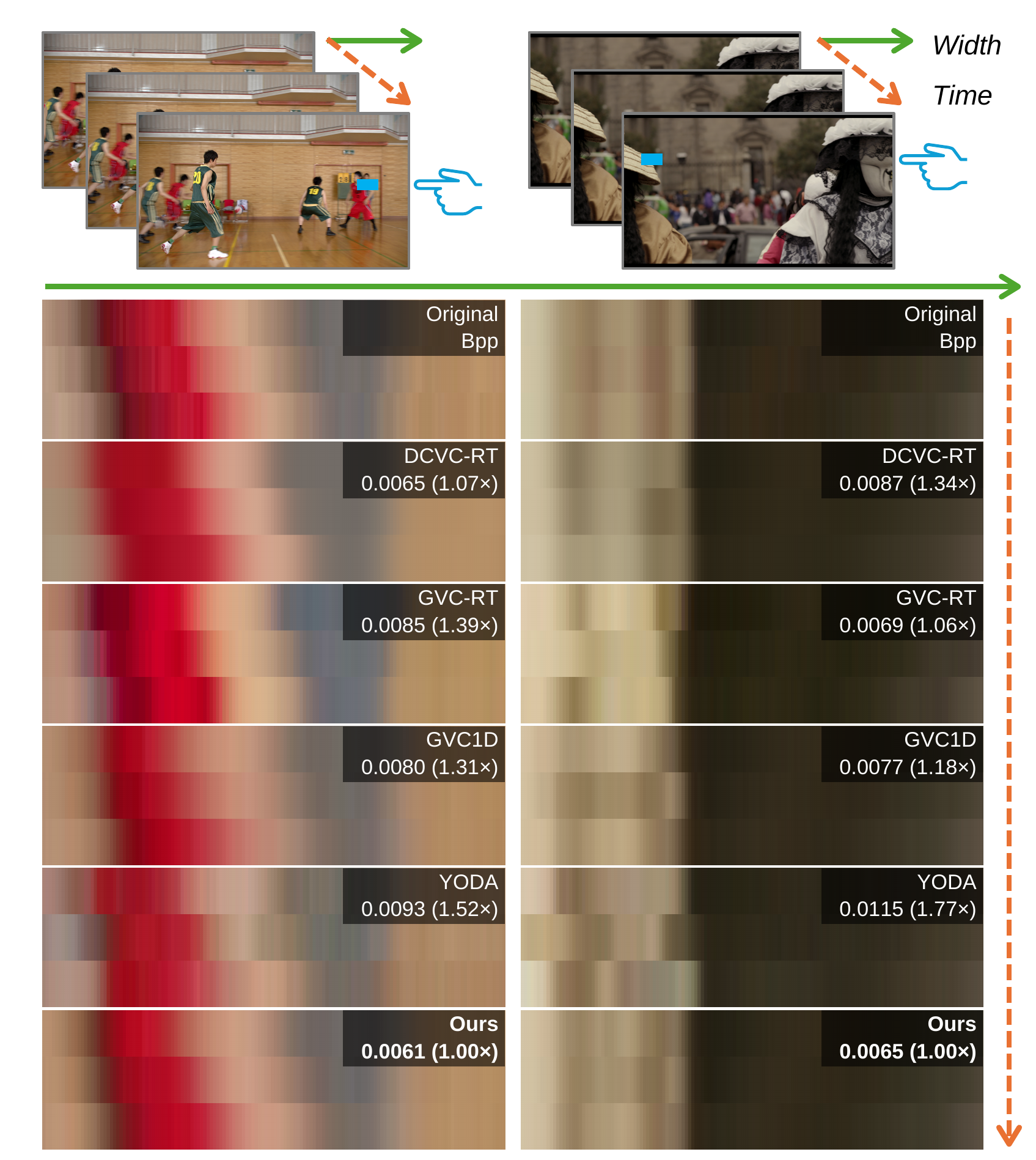}
    \caption{\textbf{Temporal consistency comparison.}
  Each space-time slice is formed by stacking the blue-marked scanlines in frame order.
ClipFactor closely matches the original slices at the lowest bitrate in both examples. }
\label{fig:temporal_consistency}
\end{figure}

\vspace{1mm}
\noindent\textbf{Temporal Consistency.}
We further evaluate the temporal consistency of our clip-level coding framework. Jointly modeling frames within each clip helps preserve color transitions and boundary motion over time. Each space-time slice stacks the same scanline across consecutive frames, making abrupt color changes and irregular boundary motion visible. As shown in Fig.~\ref{fig:temporal_consistency}, ClipFactor more closely matches the original space-time slices than prior codecs while using the lowest bitrate in both examples. In addition to the qualitative comparison, temporal consistency is quantitatively evaluated using FloLPIPS.The corresponding rate-distortion curves are provided in the supplementary material.

\vspace{1mm}
\noindent\textbf{Efficiency Analysis.}
As shown in Table~\ref{tab:Complexity Analysis}, ClipFactor achieves lower per-frame encoding and decoding times than the evaluated generative video codecs, including diffusion-based methods. ClipFactor processes video at the chunk level. The encoder codes appearance once per chunk, amortizing its cost across frames, and represents their motion with a compact latent. The decoder combines the shared appearance and motion latent to reconstruct all frames in the chunk jointly. Compared with prior generative video codecs evaluated in our study, ClipFactor also achieves a state-of-the-art rate–perception trade-off.

\begin{table}[t]
    \centering
    \footnotesize
    \caption{Average encoding and decoding time per frame
    at $1920\times1080$, measured on a single
    NVIDIA RTX PRO 6000 GPU.}
    \label{tab:Complexity Analysis}
    \setlength{\tabcolsep}{4pt}
    \renewcommand{\arraystretch}{1.05}

    \begin{tabularx}{\linewidth}{
        @{}l
        >{\centering\arraybackslash}X
        >{\centering\arraybackslash}X@{}
    }
        \hline
        Model & Enc. Time (s) & Dec. Time (s) \\
        \hline
        GLC-Video \cite{qi2025glc} & 0.143 & 0.208 \\
        YODA \cite{li2026yoda}     & 0.850 & 0.534 \\
        GVC1D \cite{zheng2026gvc1d}    & 0.238 & 0.195 \\
        \rowcolor{lightpurple}
        Ours      & 0.086 & 0.098 \\
        \hline
    \end{tabularx}
\end{table}

\vspace{1mm}
\noindent\textbf{Bitrate Breakdown.}
Table~\ref{tab:bitrate_breakdown} reports the appearance and motion
bitrates at one operating point on three datasets.
Both rates are normalized by the total number of video pixels,
amortizing the cost of one coded reference frame over the 16 frames
in each clip. 
In general, ClipFactor allocates a higher fraction of bitrates to the motion branch than to the appearance one. In addition, datasets with more pronounced motion (\textit{e.g.}, HEVC-B and MCL-JCV) spend more bitrates on the motion branch.

\begin{table}[t]
    \centering
    \footnotesize
    \caption{Bitrate breakdown at one operating point.
    Appearance and motion rates are reported in bpp, with their shares of the total bitrate in parentheses.}
    \label{tab:bitrate_breakdown}
    \setlength{\tabcolsep}{3pt}
    \renewcommand{\arraystretch}{1.05}
    \begin{tabularx}{\columnwidth}{@{}l>{\centering\arraybackslash}X>{\centering\arraybackslash}Xc@{}}
        \toprule
        Dataset & Appearance & Motion & Total \\
        \midrule
        HEVC-B ~\cite{flynn2013hevc}  & 0.0021 (29.5\%) & 0.0050 (70.5\%) & 0.0071 \\
        UVG ~\cite{mercat2020uvg}     & 0.0027 (40.7\%) & 0.0039 (59.3\%) & 0.0066 \\
        MCL-JCV ~\cite{wang2016mcljcv} & 0.0020 (26.2\%) & 0.0055 (73.8\%) & 0.0075 \\
        \bottomrule
    \end{tabularx}
\end{table}

\section{Conclusion}
\label{sec:conclusion}

In this paper, we present ClipFactor, a generative
video compression framework designed for
ultra-low bitrates. By decomposing each clip
into a compressed reference frame and a compact
motion representation, our framework effectively
exploits intra-clip redundancy while preserving
essential appearance and motion information.
To further capture temporal dependencies across
consecutive clips, we introduced a decoupled temporal memory mechanism that enhances
motion encoding, appearance conditioning, and
video reconstruction.
Combined with efficient entropy coding,
ClipFactor achieves SOTA perceptual
rate-distortion performance on HEVC Class B,
UVG, and MCL-JCV.
Extensive experiments show that ClipFactor achieves a better perceptual
rate-distortion trade-off than prior codecs in the ultra-low bitrate
regime. Qualitative comparisons further show that ClipFactor better
preserves fine textures and structural details, such as lettering and
object boundaries at  lower bitrates.

\clearpage
\section{LLM Usage Statement}
We used ChatGPT to assist with text editing, coding, experimental design  and analysis of results. No LLMs or AI tools were used for synthetic data generation, dataset creation or developing research ideas. We did not provide the full manuscript or major parts of it to an LLM provider to obtain reviewer-style feedback. The authors take full responsibility for all submitted content, regardless of any LLM or AI-tool use.

{
    \small
    \bibliographystyle{ieeenat_fullname}
    \bibliography{main}
}

\clearpage
\setcounter{page}{1}
\maketitlesupplementary

\section{Training Details}
\label{sec:training}

We train ClipFactor on OpenVid-HD~\cite{nan2025openvid}
using a progressive three-stage training strategy.
The reconstruction network is initialized from our
reconstruction-adapted Reducio-VAE~\cite{tian2025reducio}
checkpoint.
We first adapt the reconstruction and memory modules
to quantized motion representations, followed by
rate-distortion optimization to jointly improve
reconstruction quality and coding efficiency.
Finally, inspired by progressive long-sequence
training in neural video compression
~\cite{li2026dcvcuf}, we gradually increase the
spatial resolution and training sequence length
to improve high-resolution reconstruction and
long-term temporal modeling.

\vspace{1mm}
\noindent\textbf{The First Stage.}
We adapt our model to quantized motion latents using $256\times256$
video crops.
During training, one of eight quantization levels
is randomly sampled for each training sequence.
We optimize reconstruction quality without rate
regularization. The reconstruction loss is defined as:
\begin{equation}
\begin{aligned}
\Ls_{\mathrm{stage1}}
&= \lVert \vx - \hat{\vx} \rVert_2
   + \evlambda_{\mathrm{LPIPS}}\Ls_{\mathrm{LPIPS}} \\
&\quad + \evlambda_{\mathrm{adv}}\Ls_{\mathrm{adv}}
   + \evlambda_{\mathrm{DISTS}}\Ls_{\mathrm{DISTS}}.
\end{aligned}
\label{eq:reconstruction_loss}
\end{equation}
Here, $\Ls_{\mathrm{LPIPS}}$ and $\Ls_{\mathrm{DISTS}}$
denote the LPIPS and DISTS perceptual
losses~\cite{zhang2018unreasonable,ding2020image},
and $\Ls_{\mathrm{adv}}$ denotes the adversarial
loss~\cite{goodfellow2014gan}.
We set $\evlambda_{\mathrm{LPIPS}}=1.1$,
$\evlambda_{\mathrm{adv}}=0.1$, and
$\evlambda_{\mathrm{DISTS}}=0.25$.
We compute $\Ls_{\mathrm{stage1}}$ for each reconstructed
frame and average it over all frames in the training sequence.
We use a cosine learning rate schedule with a maximum
learning rate of $10^{-4}$.

\vspace{1mm}
\noindent\textbf{The Second Stage.}
We introduce rate regularization and jointly optimize the
motion reconstruction network, memory modules, and entropy model.
We divide each training sequence into $K$ consecutive coding clips
and minimize the rate--distortion objective:
\begin{equation}
\Ls_{\mathrm{stage2}}
= \frac{1}{K}\sum_{k=1}^{K}
  \left(R_k + \evlambda_q \Ls_{\mathrm{stage1},k}\right),
\label{eq:training_rd}
\end{equation}
where $R_k$ is the estimated bitrate of the latents and
hyperlatents for clip $k$, measured in bits per source pixel.
$\Ls_{\mathrm{stage1},k}$ is the reconstruction loss defined in
 Eq.~(\ref{eq:reconstruction_loss}), averaged over the frames in clip $k$.
At each iteration, we uniformly sample $\evlambda_q$ from eight
logarithmically spaced values in $[0.056, 1.2]$ and use the same
value for all clips in the training sequence.
We progressively increase the training sequence length
from 32 to 128 frames.

\vspace{1mm}
\noindent\textbf{The Third Stage.}
We fine-tune the model at a learning rate of $10^{-5}$.
During fine-tuning, we progressively increase the training
resolution from $512\times512$ crops to full-resolution
$1920\times1080$ frames and extend the training sequence
length from 32 to 128 frames.
We propagate memory states across consecutive clips without
detaching their computation graphs, allowing reconstruction
losses from later clips to optimize earlier memory updates.
We perform one backward pass and one optimizer update per
sequence. We use activation checkpointing~\cite{gruslys2016memory} and compute the perceptual loss frame by frame to reduce memory consumption.

\section{Experiments}
\label{sec:evaluation_details}

This section describes the evaluation protocol and presents
additional quantitative and qualitative results.

\subsection{Evaluation Details}
\label{sec:datasets_preprocessing}
For our local experiments, we use the first 96 frames of each
sequence in HEVC Class B~\cite{flynn2013hevc},
UVG~\cite{mercat2020uvg}, and MCL-JCV~\cite{wang2016mcljcv}.
We resize each $1920\times1080$ RGB frame to $1820\times1024$
and then center-crop it to
$1792\times1024$. The resulting RGB frames serve as the common
inputs and as references for computing quality metrics in all
local runs.

\vspace{-4mm}
\paragraph{Conventional Codecs.}
We evaluate HM-16.25 ~\cite{hm1625}, VTM-17.0 ~\cite{vtm170}, and ECM-5.0 ~\cite{ecm50} in low-delay mode.
We use the BT.709 matrix to convert the preprocessed RGB frames
to full-range 10-bit YUV~4:4:4 before encoding, and convert
the decoded frames back to RGB for quality evaluation.
The official configuration files are
\texttt{encoder\_\allowbreak lowdelay\_\allowbreak main\_\allowbreak rext.cfg}
for HM,
\texttt{encoder\_\allowbreak lowdelay\_\allowbreak vtm.cfg}
for VTM, and
\texttt{encoder\_\allowbreak lowdelay\_\allowbreak ecm.cfg}
for ECM.

\vspace{-4mm}
\paragraph{Learned Baselines.}
We use the released
checkpoints and follow each codec's documented temporal settings. We evaluate GLC-Video~\cite{qi2025glc} and GVC1D~\cite{zheng2026gvc1d} at four operating
points each, with a state-reset interval of 32 frames.
For YODA~\cite{li2026yoda}, we use four released checkpoints and an intra
period of 32 frames. For DCVC-FM~\cite{li2024dcvcfm},DCVC-RT~\cite{jia2025dcvcrt} and GVC-RT~\cite{dang2026gvcrt}, we set the
intra period to $-1$, with state-reset intervals of 96,64
and 96 frames, respectively. For GNVC-VD, we use the rate-perception results reported by Mao et al.~\cite{mao2026gnvcvd}. Their protocol also
evaluates the first 96 frames of each sequence, with
quality measured at the original spatial resolution.

\vspace{-4mm}
\paragraph{ClipFactor.}
We encode the first 96 frames of each sequence as six consecutive
16-frame clips. The recurrent states are carried across all six clips without a reset.

\begingroup
\setlength{\dbltextfloatsep}{4pt}
\begin{figure*}[!t]
    \begingroup
    \centering
    \captionsetup{type=figure}
    \includegraphics[
        width=\textwidth,
        height=0.82\textheight,
        keepaspectratio
    ]{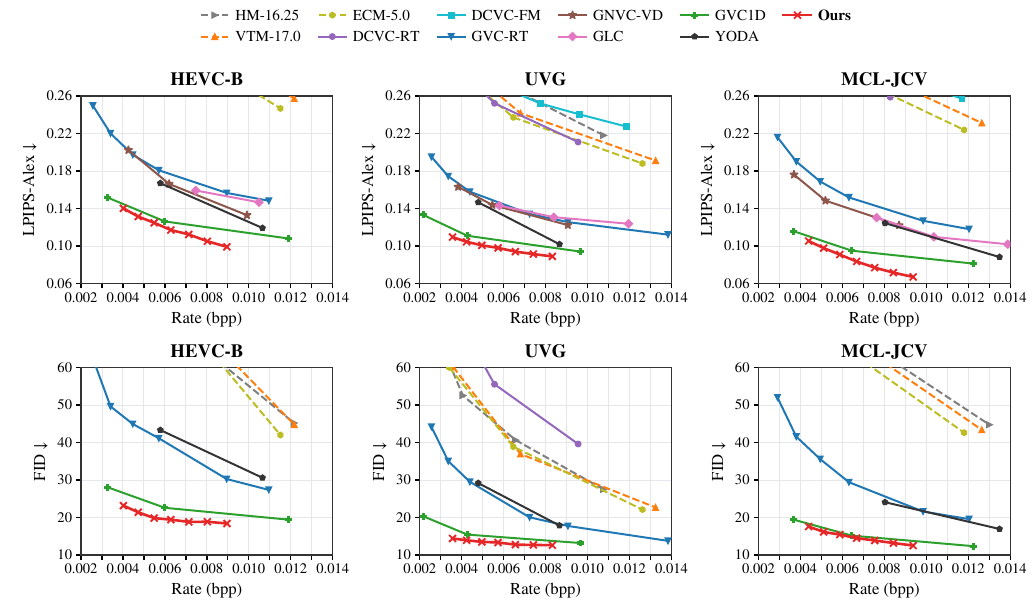}
    \caption{
        \textbf{Rate-distortion curves in terms of LPIPS-Alex~\cite{zhang2018unreasonable}
        and FID~\cite{heusel2017gans} on HEVC Class B~\cite{flynn2013hevc}, UVG~\cite{mercat2020uvg}, and MCL-JCV~\cite{wang2016mcljcv}.}   }
    \label{fig:lpips_alex_fid_2x3}
    \par
    \endgroup
    \vspace{5pt}
    \begingroup
    \centering
    \captionsetup{type=figure}
    \includegraphics[
        width=\textwidth,
        height=0.82\textheight,
        keepaspectratio
    ]{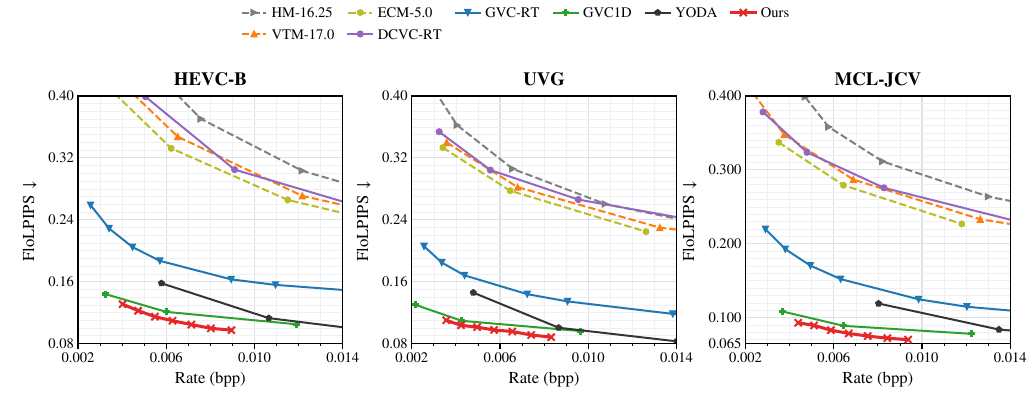}
    \caption{
       \textbf{Rate-distortion curves in terms of FloLPIPS~\cite{danier2022flolpips}
        on HEVC Class B~\cite{flynn2013hevc}, UVG~\cite{mercat2020uvg}, and MCL-JCV~\cite{wang2016mcljcv}.}   }
    \label{fig:supp_flolpips}
    \par
    \endgroup
\end{figure*}

\subsection{Additional Quantitative Results}
\label{sec:Quantitative Results supp}
Figure~\ref{fig:lpips_alex_fid_2x3} presents additional
rate-distortion comparisons in terms of LPIPS-Alex~\cite{zhang2018unreasonable} and FID~\cite{heusel2017gans}
on HEVC Class B, UVG, and MCL-JCV.
Across all three benchmarks, ClipFactor achieves lower
LPIPS-Alex and FID at comparable bitrates, indicating
improved perceptual fidelity and closer alignment between
the reconstructed and reference frame distributions.

Figure~\ref{fig:supp_flolpips} reports rate-distortion
curves in terms of FloLPIPS~\cite{danier2022flolpips}.
ClipFactor achieves lower FloLPIPS at comparable bitrates
across all three benchmarks.
These results complement the LPIPS-Alex and FID evaluations,
providing further evidence of improved spatiotemporal
perceptual quality at ultra-low bitrates.

\begin{figure*}[ht]
\centering
\includegraphics[width=\textwidth,draft=false]{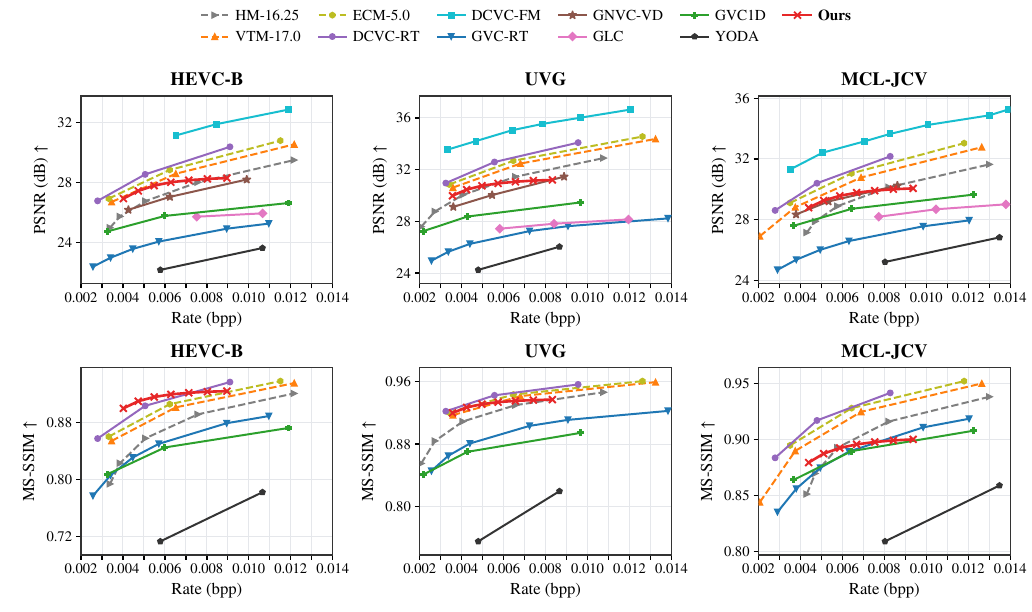}
    \vspace{-0.6cm}
    \caption{
        \textbf{Rate-distortion curves in terms of PSNR
        and MS-SSIM~\cite{wang2003multiscale} on HEVC Class B~\cite{flynn2013hevc}, UVG~\cite{mercat2020uvg}, and MCL-JCV~\cite{wang2016mcljcv}.}
    }
    \label{fig:psnr_ms_ssim_2x3}
\end{figure*}

Figure~\ref{fig:psnr_ms_ssim_2x3} further compares PSNR
and MS-SSIM~\cite{wang2003multiscale}.
Compared with GVC1D and YODA, ClipFactor achieves higher
values for both metrics, suggesting that its perceptual
gains are accompanied by improvements in pixel-level
fidelity and structural similarity. Although distortion-oriented codecs such as DCVC-FM
achieve higher PSNR, the perceptual metrics reported here
and the visual comparisons in the main paper highlight
the strengths of ClipFactor in preserving visually
meaningful details at ultra-low bitrates.

\subsection{Additional Qualitative Results}
\label{sec:additional_qualitative_results}

Figure~\ref{fig:comparison_roisupple} presents additional
qualitative comparisons on HEVC Class B, UVG, and MCL-JCV.
The enlarged regions highlight differences in the
reconstruction of fine structures and local textures.
ClipFactor preserves these details while using lower
bitrates than the compared baselines, producing visually
natural reconstructions with fewer noticeable artifacts.
These examples complement the quantitative results and
further illustrate the effectiveness of ClipFactor for
perceptual video compression at ultra-low bitrates.

\clearpage
\begin{figure*}[p]
    \centering
    \includegraphics[
        width=\textwidth
    ]{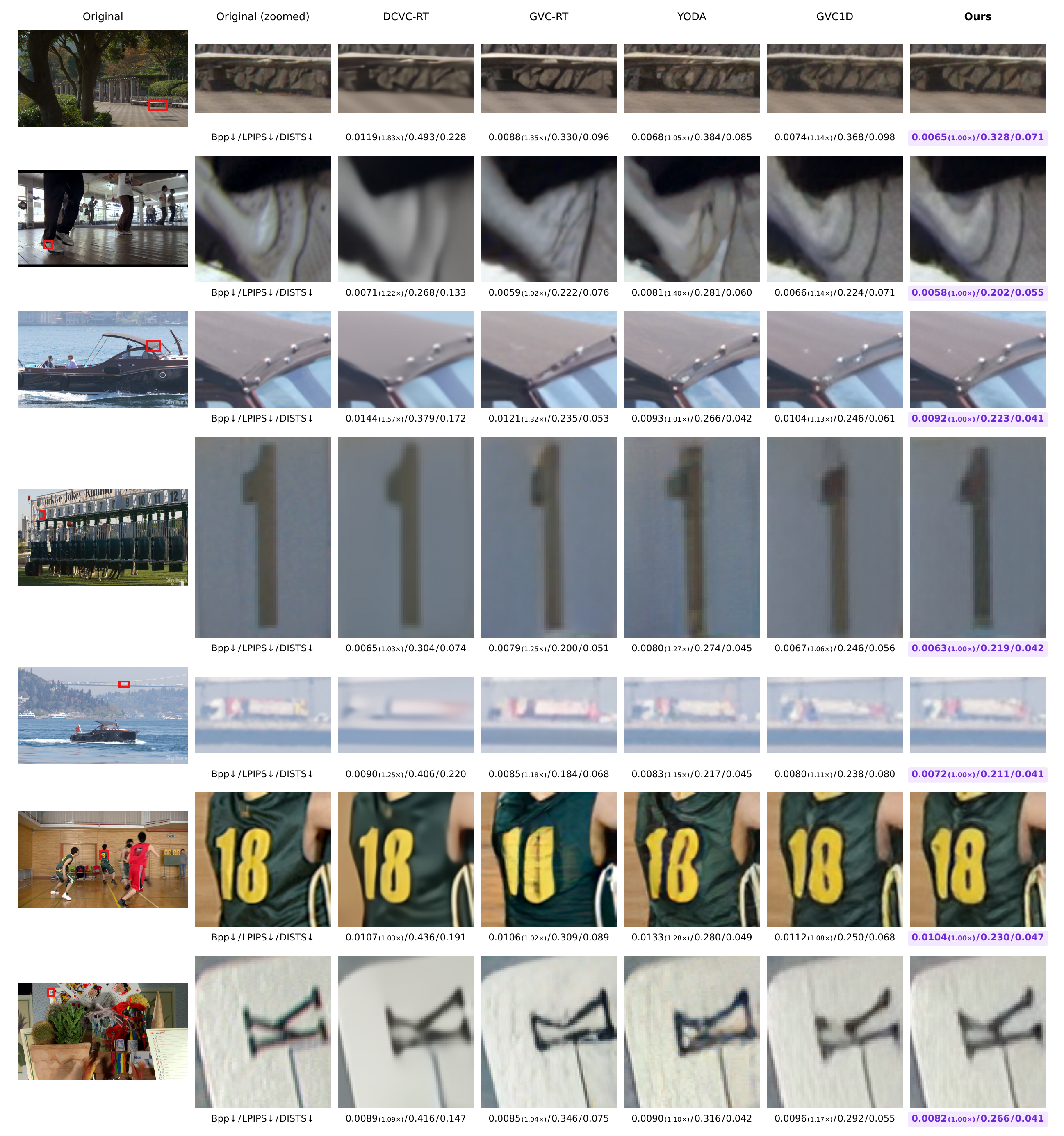}
    \caption{
        \textbf{Additional qualitative comparisons on
        HEVC Class B~\cite{flynn2013hevc}, UVG~\cite{mercat2020uvg}, and MCL-JCV~\cite{wang2016mcljcv}.}
    }
    \label{fig:comparison_roisupple}
\end{figure*}


\end{document}